# Naturally canalized sound and heat in a van der Waals metal

Fuyang Tay[1,2,*], S. L. Moore[1], Enrico Di Lucente[3], André Koch Liston[2], Emma Lian[2], Andrea S. Dai[2], Yongseok Hong[2], Alexander Skrypek[3], Ding Xu[2], Shan-Wen Cheng[2], Willa Mihalyi-Koch[2], Noah Bussell[2], Simon Blackhurst[2], Agata Azzolin[2], Suheng Xu[1], Yifan Su[1], Francesco L. Ruta[1,3], Jordan Cox[2], Daniel G. Chica[2], Andrew J. Millis[1], Colin Nuckolls[2], Xavier Roy[2], Michele Simoncelli[3], D. N. Basov[1,*], Milan Delor[2,*]

[1]Department of Physics, Columbia University, New York, NY, USA.
[2]Department of Chemistry, Columbia University, New York, NY, USA.
[3]Department of Applied Physics and Applied Mathematics, Columbia University, New York, NY, USA.

[*]Corresponding authors: fuyang.tay@columbia.edu; db3056@columbia.edu; milan.delor@columbia.edu

## Abstract

Achieving directional transport of sound and heat at the nano- and microscale is a central goal of materials science, with important implications for acoustic devices[1–5], thermal management[6–10], and quantum transduction[11–13]. Unlike electrons, phonons – the quanta that carry sound and heat – are neutral lattice excitations, precluding control over their propagation by external fields[1,14]. Existing approaches based on nanostructuring and dimensional confinement operate only over narrow frequency bands that limit functionality and introduce disorder that degrade transport[1–5,9,15]. Here, we establish intrinsic bonding hierarchy as a materials-based route to acoustic phonon canalization and directional heat transport. We demonstrate this principle in the van der Waals metal $MoOCl_2$[16–21], which combines strong in-plane elastic anisotropy with unusually weak inter-axis and shear coupling, resulting in naturally self-collimated phonons. Using ultrafast optical microscopy[22–24], we directly image coherent acoustic phonons in $MoOCl_2$ and reveal high-velocity sound waves exhibiting minimal transverse spreading over tens of micrometers. This bonding-encoded phonon canalization persists over a broad frequency range, allowing lateral acoustic cavities to form spontaneously in unpatterned crystals. The same principle governs the much higher-frequency phonons that carry heat in $MoOCl_2$, producing an in-plane thermal diffusivity anisotropy of up to 3.8, the largest reported among van der Waals materials. These results establish bonding hierarchy as a general design principle for directional transport over a broad frequency range, from coherent sound to diffusive heat.

## Introduction

Modern technologies rely on the ability to generate, confine, and route electrons with high precision. Achieving comparable control over phonons, the carriers of sound, strain, and heat in solids, could enable new approaches to micro- and nanoscale thermal management, acoustic information processing, quantum transduction, and the control of coupled electronic, optical, and magnetic states[6,11–13,25–30]. Unlike electrons, however, phonons are neutral collective lattice excitations spanning broad ranges of frequency, momentum, and polarization, and cannot generally be directed using external electric or magnetic fields. Engineered directional phonon transport has been pursued primarily through physical confinement in nanowires and nanotubes or through patterned phononic crystals and acoustic metamaterials[1–5,31,32]. These artificial structures reshape elastic wave propagation through boundary confinement, Bragg interference, or local resonances, but each approach entails fundamental tradeoffs: confinement introduces boundary scattering and discrete transverse modes, interference-based control requires phase coherence and wavelength-scale structuring, and resonant responses are inherently bandwidth limited[1–5,7–9,15]. These constraints become even more consequential when considering heat transport at room temperature, which involves a broad spectrum of thermal phonons with widely varying wavelengths and mean free paths. Achieving long-range directional transport across these distinct regimes, from broadband coherent phonon propagation to room-temperature diffusive heat flow, remains an outstanding challenge.

A different strategy to broadband directional transport is to encode it directly in the crystal structure of solids, for example through bonding anisotropy. Concentrated phonon fluxes along preferred crystallographic directions have been demonstrated in elastically anisotropic solids[33–38]. However, realizing intrinsic phonon canalization, a concept adapted from photonics where phonon waves naturally self-collimate to yield unidirectional, diffractionless and low-loss transport[39–42], requires a rarely achieved form of mechanical hierarchy. There must be a large contrast in elastic stiffness along orthogonal axes, and crucially minimal coupling between the axes, reducing the effective dimensionality of phonon propagation to one. Transition metal oxyhalides are a promising platform to demonstrate this hierarchy due to the inherent local anisotropy introduced by mixed-anion coordination[17,43–45]. The van der Waals (vdW) $\mathrm{MO}X_2$ compounds, where M is a transition metal and $X$ = Cl, Br, I, contain rigid metal oxygen bonds along one in-plane axis and softer metal halogen linkages along the other (illustrated for $\mathrm{MoOCl_2}$ in Fig. 1a); because the M–O and M–X bonds are orthogonal, these materials are promising candidates for both large elastic anisotropy and weak inter-axis coupling. The choice of transition metal tunes the structure through differing tendencies toward lattice instabilities, such as Peierls and/or polar distortions, which can further shape the elastic constants[19,45]. While this anisotropy is known to translate to the electronic and optical properties of transition metal oxyhalides[46–49], whether it can also produce highly directional acoustic and thermal transport remains unexplored.

Here, we achieve intrinsic phonon canalization in the metallic vdW transition metal oxyhalide $\mathrm{MoOCl_2}$. Using ultrafast stroboscopic scattering microscopy (stroboSCAT)[22–24], we directly visualize broadband, self-collimated coherent acoustic phonons (CAPs) that remain collimated along the crystallographic *a* axis, with frequencies reaching the hypersonic regime and a high group velocity of 10.1 km $\mathrm{s^{-1}}$ (Fig. 1a). This natural broadband collimation enables the formation of lateral gigahertz phononic cavities in single crystals without lithographic patterning. Phonon canalization also manifests in diffusive thermal transport, yielding an in-plane thermal diffusivity anisotropy ratio of up to 3.8 at room temperature, the highest reported among vdW materials. These findings demonstrate that the tunable coordination environments of mixed-ion crystals enable much sought-after broadband control of phonon flow.

## Intrinsic canalization of acoustic phonons in $\mathrm{MoOCl_2}$

To understand the physical basis of phonon canalization, we first consider the geometry of the phonon isofrequency contours (IFCs). For a given phonon branch and frequency, an IFC traces the allowed wavevectors $\mathbf{k}$ in momentum space, whereas energy propagates along the group velocity, $\mathbf{v}_g$, which is normal to the contour at each $\mathbf{k}$. In an isotropic two-dimensional (2D) medium, the IFC is circular and the corresponding group velocities point radially outward, producing expanding circular wavefronts (Fig. 1b). By contrast, elastic anisotropy distorts the IFC and redistributes the group velocity directions, giving rise to preferential phonon propagation along specific crystallographic directions. This phenomenon, known as phonon focusing[33–38], has been investigated in bulk crystals, where concentrated acoustic energy fluxes form along selected directions (Supplementary Fig. 1). A distinct canalization regime emerges when sufficiently strong elastic anisotropy produces an elongated IFC with extended, nearly flat segments (Fig. 1c). Rather than forming focused fluxes, a broad range of wavevectors map onto collinear group velocities, producing collimated phonon beams. In real space, this produces self-collimated propagation, in which the phonon wavepackets travel with minimal transverse spreading over long propagation distances, in the absence of physical lateral confinement[5,39–42].

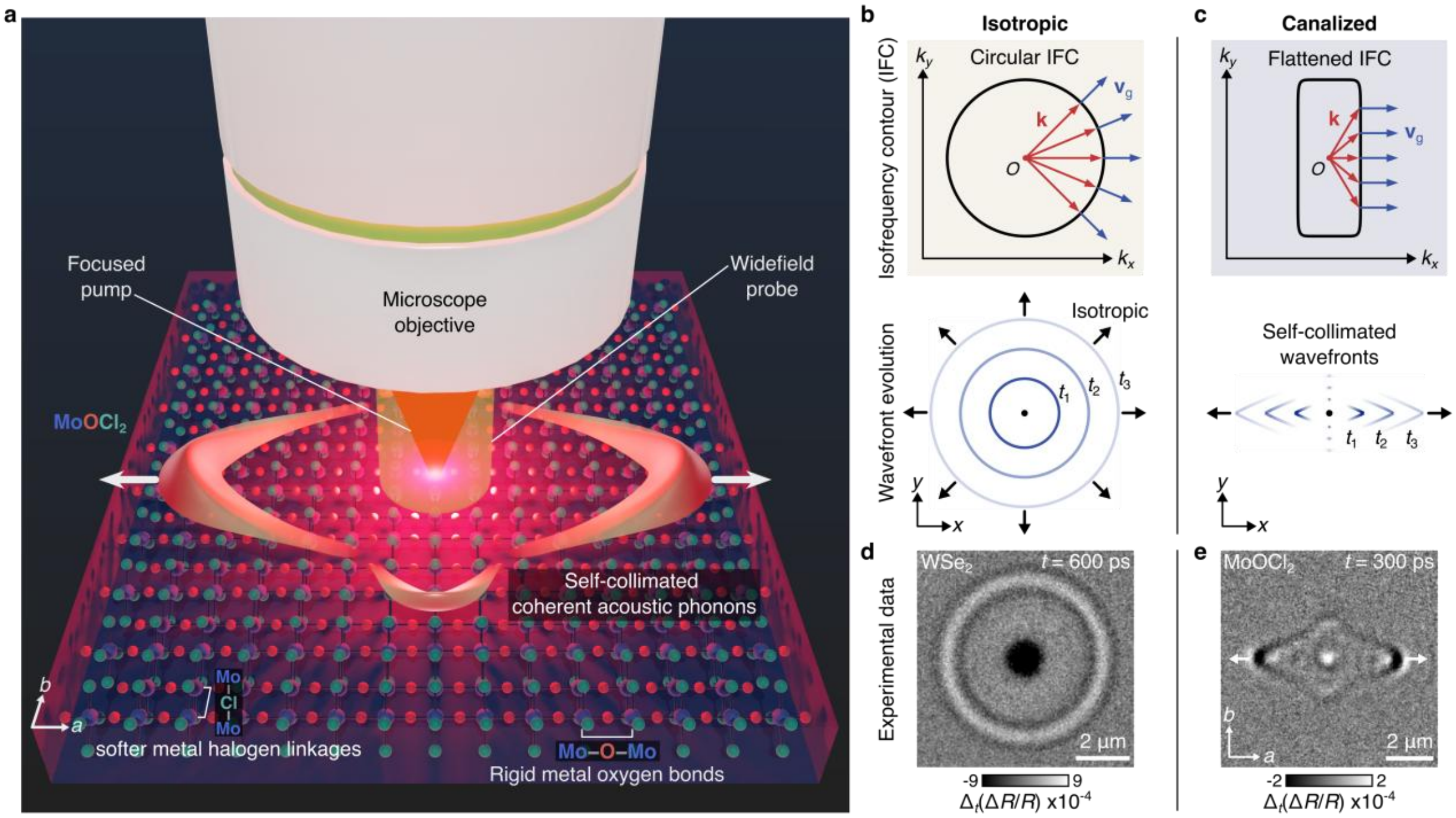

**Fig. 1. Canalized phonon propagation in $MoOCl_2$. a,** Schematic of ultrafast pump-probe imaging of self-collimated coherent acoustic phonons (CAPs) in a $MoOCl_2$ crystal. A focused pump pulse locally excites the sample and launches CAPs, while a widefield probe images the transient reflectance response. The red wavefronts schematically represent self-collimated CAPs propagating predominantly along the crystallographic *a* axis. **b–c,** Schematics of phonon propagation in (**b**) an isotropic medium and (**c**) an anisotropic medium exhibiting phonon canalization. The direction of energy flow is determined by the group velocity, $\mathbf{v}_g$, which is normal to the isofrequency contour (IFC) in wavevector $\mathbf{k}$ space, with $O$ denoting the origin. A circular IFC produces radially distributed group velocities and expanding circular wavefronts. By contrast, extended flat segments of a canalized IFC map a broad range of wavevectors onto nearly collinear group velocities, producing self-collimated wavefronts with minimal transverse spreading. The labels $t_1$–$t_3$ denote successive time delays. **d–e,** Ultrafast stroboSCAT images of CAP propagation in (**d**) $WSe_2$ and (**e**) $MoOCl_2$ crystals, showing isotropic radial spreading in $WSe_2$ and canalized propagation in $MoOCl_2$. The images show the difference between transient reflectance images acquired at consecutive pump–probe delays separated by 20 ps, denoted $\Delta_t(\Delta R/R)$, where $\Delta R/R = (R_{\text{pump,on}} - R_{\text{pump,off}})/R_{\text{pump,off}}$.

We directly visualize isotropic vs. canalized phonon propagation in vdW crystals using ultrafast stroboSCAT[22], an established non-contact spatiotemporal optical microscope[50,51] approach based on interferometric scattering[52] that images quasiparticle transport with high spatial and temporal resolution (Fig. 1a, d–e). To image CAPs, a focused optical pump generates a localized hot spot that launches propagating sound waves through thermoelastic stress, and a time-delayed widefield probe images their propagation through transient reflectivity changes in the optical range, $\Delta R/R = (R_{\text{pump,on}} - R_{\text{pump,off}})/R_{\text{pump,off}}$[53,54] (Supplementary Fig. 2). The imaged wavepackets are identified as CAPs based on their propagation timescales and measured velocities[55,56], with this assignment further supported below by the measured phonon dispersions and elastic modeling. To isolate the rapidly propagating CAPs from the slowly varying background, we define $\Delta_t(\Delta R/R)$ as the difference between $\Delta R/R$ images acquired at consecutive pump–probe delays (Supplementary Note 2). Figure 1d displays snapshots imaged in stroboSCAT for the in-plane isotropic vdW semiconductor $WSe_2$, where CAPs form a circular ring that expands uniformly away from the excitation spot. In striking contrast, $MoOCl_2$ exhibits narrow CAP wavefronts propagating predominantly along a single crystallographic axis (Fig. 1e). This propagation pattern in $MoOCl_2$ corresponds to self-collimated wavefronts expected from a rectangular-like IFC with extended flat segments.

## Broadband self-collimated coherent acoustic phonon propagation

The origin of the directional propagation can be traced to the highly anisotropic bonding of $MoOCl_2$. Each layer consists of $MoO_2Cl_4$ octahedra that are corner-sharing through Mo–O–Mo bonds along the $a$ axis and edge-sharing through softer Mo–Cl–Mo bridges along the $b$ axis (Fig. 2a)[16–19,45,57]. An orbital-selective Peierls distortion yields Mo–Mo dimers along the $b$ axis formed through the $d_{xy}$ orbitals, while the $d_{xz}/d_{yz}$ orbitals remain undimerized along the Mo–O chains and form highly dispersive bands and metallicity along the $a$ axis[19–21,58]. Mechanically, dimerization can reduce the effective stiffness along the $b$ axis by introducing alternating short and long Mo···Mo distances, in contrast to the uniform Mo–O–Mo backbone along $a$. Consistent with this picture, first-principles calculations for monolayer $MoOCl_2$ predict highly anisotropic phonon dispersions, including an approximately fivefold difference in longitudinal acoustic phonon velocity between the $a$ and $b$ axes[17]. The anisotropic bonding and orbital-selective distortion that govern the electronic response of $MoOCl_2$ also shape in-plane elasticity, favoring strongly directional acoustic propagation.

Figure 2b and Supplementary Video 1 follow the CAP dynamics in an 85 nm thick $MoOCl_2$ crystal transferred onto 36 nm thick hBN on a coverslip (Supplementary Note 3). The hBN spacer reduces acoustic leakage into the substrate[59] (Extended Data Fig. 1). At 80 ps, adjacent positive and negative contrasts in $\Delta_t(\Delta R/R)$, attributed to the alternating strain field of the propagating CAPs (Supplementary Figs. 3 and 4), emerge on both sides of the excitation spot. The CAPs subsequently propagate predominantly along the $a$ axis with minimal spreading along the $b$ axis, and evolve into well defined, V-shaped wavefronts at longer delays. Weaker secondary V-shaped wavefronts are also observed along the $b$ direction, but propagate at a much lower velocity. The persistence of the narrow $a$-axis wavefronts over hundreds of picoseconds provides a direct real-space signature of highly directional, self-collimated acoustic phonon propagation (Supplementary Fig. 6).

To determine the observed phonon dispersion, we apply a three-dimensional Fourier transform to the $\Delta_t(\Delta R/R)$ images to convert the spatiotemporal images into the wavevector–frequency domain, ($k_a$, $k_b$, $f$)[60]. The ($k_a$, $f$) dispersion map at $k_b = 0.0\ \mu m^{-1}$ reveals a nearly linear acoustic branch extending up to 23 GHz (Fig. 2c), demonstrating broadband CAP generation in the ultrafast measurements. This upper frequency is set by the experimental detection limit rather than by an intrinsic cutoff of the acoustic branch: at 23 GHz, the corresponding phonon wavevector already approaches $k_a$ ~14.4 $\mu m^{-1}$, the maximum detectable in-plane wavevector for the 2.03 eV probe and an objective numerical aperture of 1.4. A linear fit to this branch provides $v_g$ = 10.1 km $s^{-1}$ along the *a* axis. By contrast, the ($k_b$, $f$) dispersion map at $k_a = 0.0\ \mu m^{-1}$ shows a slower acoustic branch below 10 GHz, with $v_g$ = 5.3 km $s^{-1}$ along the *b* axis (Fig. 2d). Isofrequency slices reveal strongly flattened, rectangular IFCs over a broad frequency range, providing direct evidence for canalized CAPs in $MoOCl_2$ (Figure 2e, with additional frequencies in Extended Data Fig. 2). The signal at the excitation position also exhibits rapid oscillations corresponding to the fundamental out-of-plane breathing mode of the flake[61], yielding $v_g$ = 4.8 km $s^{-1}$ along the out-of-plane direction (Supplementary Fig. 7). Overall, these measurements establish $MoOCl_2$ as an intrinsic quasi-1D acoustic channel that strongly canalizes phonon propagation along the *a* axis.

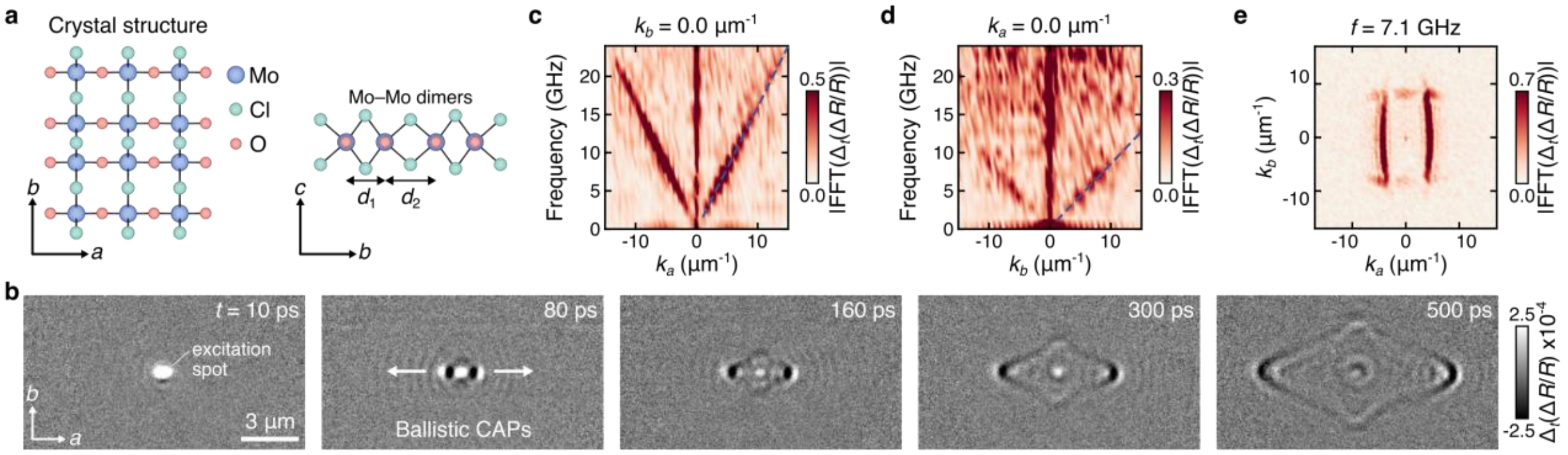

**Fig. 2. Direct visualization of ballistic self-collimated CAPs in $MoOCl_2$. a,** Top- and side view of the structure of a $MoOCl_2$ layer. The structure contains Mo–O chains along the *a* axis and Mo–Mo dimers along the *b* axis, with alternating Mo–Mo distances $d_1$ and $d_2$. **b,** Differential stroboSCAT images acquired at consecutive pump–probe delays, $\Delta_t(\Delta R/R)$ (Supplementary Fig. 2). The pump and probe photon energies are 1.72 eV and 2.03 eV, respectively. The images reveal ballistic CAP wavefronts launched from the excitation region and propagating predominantly along the *a* axis. **c–e,** Fourier-space analysis of the $\Delta_t(\Delta R/R)$ data. Two-dimensional slices of the three-dimensional Fourier-transform magnitude, $|FFT(\Delta_t(\Delta R/R))|$, are shown in (**c**) the ($k_a$, $f$) plane at $k_b = 0.0\ \mu m^{-1}$, (**d**) the ($k_b$, $f$) plane at $k_a = 0.0\ \mu m^{-1}$, and (**e**) the ($k_a$, $k_b$) plane at $f$ = 7.1 GHz, where $k$ and $f$ denote wavevector and frequency, respectively. The spectra exhibit linear acoustic dispersions and a strongly flattened isofrequency contour, characteristic of self-collimated CAP propagation in $MoOCl_2$. Blue dashed lines in (**c**) and (**d**) are linear fits to the acoustic branches. Data were acquired at room temperature.

Strikingly, the suppressed transverse spreading associated with self-collimation allows the CAPs to remain spatially localized and efficiently trapped within the $MoOCl_2$ crystal over many nanoseconds, even after multiple edge reflections (Supplementary Note 6, Supplementary Fig. 8), thus forming a lateral acoustic self-cavity. We follow these dynamics over an 8 ns delay window (Fig. 3a, best visualized in Supplementary Video 2). The acoustic wavefronts appear broader than those in Fig. 2b because of the longer pulse duration used in this measurement (Methods). $MoOCl_2$ flakes commonly exfoliate into rectangular geometries with sharp edges approximately perpendicular to the *a* axis, providing naturally aligned reflecting boundaries for the canalized CAPs. At 1.0 ns, the CAPs reach the lateral flake edges and reflect with a phase reversal of the stroboSCAT contrast. The reflected wavefronts subsequently counterpropagate and reach the opposite edges for a second reflection at 2.4 ns. More than five edge reflections are observed at room temperature, corresponding to a cumulative propagation distance of about 80 μm, as visualized in the spatiotemporal evolution of a horizontal cross-section extracted from the center of the image series (Fig. 3b). The observed repeated edge reflections and sustained lateral confinement are well reproduced by finite-element simulations of elastic-wave propagation in $MoOCl_2$ (Supplementary Video 3).

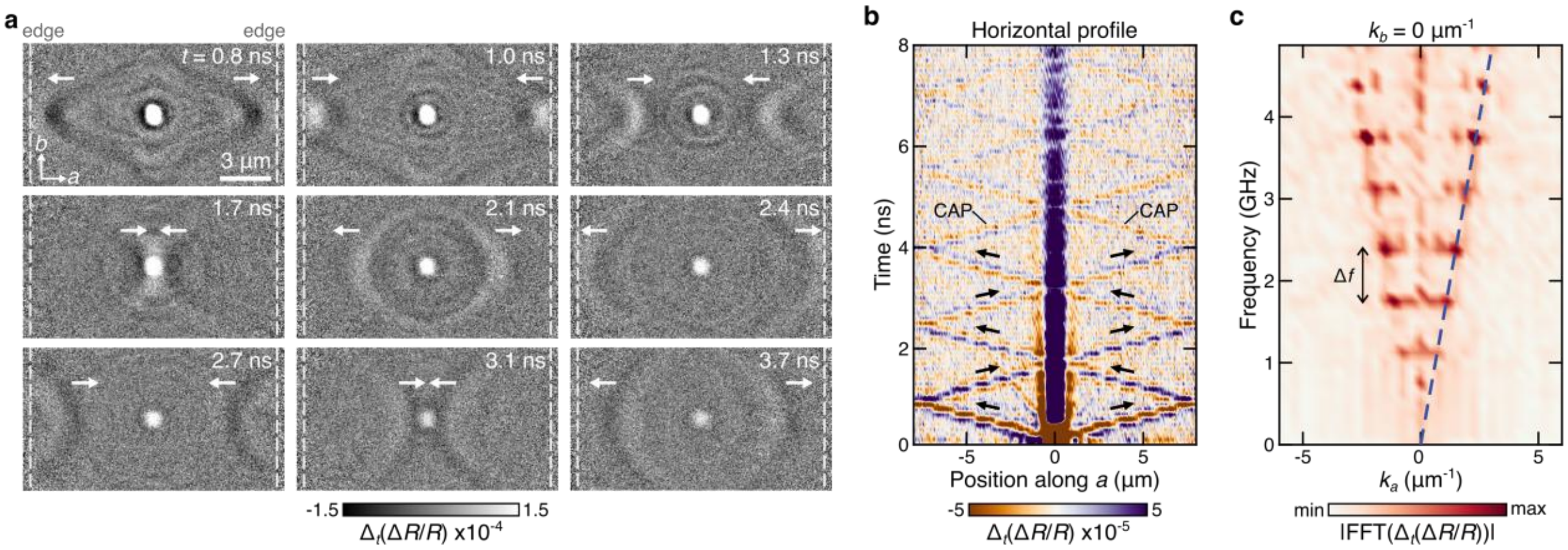

**Fig. 3. Natural lateral acoustic cavity formed by canalized CAPs. a,** Nanosecond-timescale stroboSCAT $\Delta_t(\Delta R/R)$ images showing repeated reflections of self-collimated CAPs within a $MoOCl_2$ crystal. Dashed vertical lines mark the lateral flake edges, and white arrows indicate the instantaneous propagation direction of the CAP wavefronts. The broader wavefronts compared with those in Fig. 2 result from the longer pulse duration used in this measurement. **b,** Spatiotemporal map of the horizontal profile extracted from (**a**), showing counter-propagating CAP trajectories along the *a* axis and repeated reflections off the crystal edge running parallel to the *b* axis following excitation at $x = 0$ μm. The CAPs remain detectable throughout the measured time window up to 8 ns, corresponding to a cumulative propagation distance of approximately 80 μm at room temperature. **c,** ($k_a$, $f$) slice of the three-dimensional Fourier magnitude, $|\mathrm{FFT}(\Delta_t(\Delta R/R))|$, at $k_b = 0.0\ \mu m^{-1}$. A Gaussian mask was applied around the excitation position to suppress the localized thermal background in the spatiotemporal images. The Fourier spectrum reveals discrete resonances arising from lateral cavity confinement. The observed frequency separation, $\Delta f \approx 0.67$ GHz, is twice the cavity free spectral range due to symmetric counterpropagating wavepackets (Supplementary Note 7). The blue dashed line represents the linear *a*-axis dispersion extracted from Fig. 2c.

Fourier analysis further reveals discrete resonances along the *a*-axis acoustic dispersion up to 4.38 GHz, with an observed mode spacing of $\Delta f \approx 0.67$ GHz (Fig. 3c). This spacing corresponds to twice the cavity free spectral range because the pump launches two symmetric counterpropagating CAP wavepackets, causing the measured signal to recur after each one-way cavity transit rather than after a full round trip (Supplementary Note 7, Supplementary Fig. 10). Together with the highest resolved cavity mode frequency, the measured decay time of $\tau = 2.0 \pm 0.8$ ns (Extended Data Fig. 3) gives a quality factor of $Q = \pi\tau f \approx 27.5$. The nanosecond scale decay time is comparable in magnitude to room-temperature ringdown times reported for suspended $MoS_2$ acoustic cavities[62], although their higher operating frequencies and different confinement geometries preclude direct comparison of $Q$. Together, the combination of intrinsic phonon canalization and naturally aligned crystal boundaries enables a single unpatterned $MoOCl_2$ crystal to function simultaneously as a phonon waveguide and lateral gigahertz acoustic cavity, functionalities that conventionally require engineered structures.

## Elastic requirements for uniaxial phonon canalization

The canalization observed in $MoOCl_2$ allows us to identify the elastic conditions required for intrinsic canalization and trace them to their structural origins, providing a framework for engineering directional phonon transport in other crystals. We first compute the group velocity and slowness surfaces, $s = k/\omega$, of the acoustic branches in monolayer $MoOCl_2$ by solving the Christoffel equation within a 2D orthorhombic elastic model (see Supplementary Note 8 for details)[37]. The resulting in-plane group velocities closely reproduce the experimental values, supporting the applicability of this model to the measured crystals of finite thicknesses. The corresponding IFCs are constructed by scaling the slowness surface to a fixed frequency. This framework connects the experimentally observed wavefronts directly to the underlying elastic tensor.

| Material | Elastic constants (N/m) | | | |
| --- | --- | --- | --- | --- |
| | $C_{11}$ | $C_{22}$ | $C_{12}$ | $C_{66}$ |
| $MoOCl_2$ | 279.30 | 80.00 | 2.70 | 18.50 |
| $WSe_2$ | 120.40 | 120.40 | 23.10 | 48.65 |
| $NbOI_2$ | 75.60 | 62.00 | 5.30 | 13.60 |

**Table 1. Elastic constants of monolayer $MoOCl_2$, $WSe_2$, $NbOI_2$.** $C_{11}$ and $C_{22}$ determine the principal longitudinal stiffnesses along the orthogonal axes, $C_{12}$ governs inter-axis coupling, and $C_{66}$ describes shear coupling. The values are obtained from first-principle studies[17,44,63].

Figure 4a compares the experimental CAP wavefront in $MoOCl_2$ with the calculated group velocity surface and IFC of the quasi-longitudinal acoustic (qLA) branch. The group velocity surface exhibits an elongated diamond-like shape that closely reproduces the observed wavefront. The calculated qLA group velocities are 10.7 km $s^{-1}$ and 5.7 km $s^{-1}$ along the $a$ and $b$ axes, respectively, in good agreement with the values measured for the thin flake. Correspondingly, the calculated qLA IFC is rounded-rectangular, with extended flat segments oriented along the $b$ axis, matching the experimental IFCs (Fig. 2e, Extended Data Fig. 2). The agreement in wavefront shape, group velocity, and IFC geometry identifies the self-collimated CAPs as predominantly qLA. This mode assignment is further supported by the polarization-dependent measurements (Extended Data Fig. 4). Optical excitation also launches a quasi-transverse acoustic (qTA) branch propagating along the $b$ axis (Extended Data Fig. 5), which is consistent with the cusp-like features in the experimental IFCs (Fig. 2e, Extended Data Fig. 2b). We therefore attribute the weaker conical wavefronts near the $b$ direction to contributions from both the $b$-axis component of the qLA branch and qTA phonons propagating along the $b$ axis.

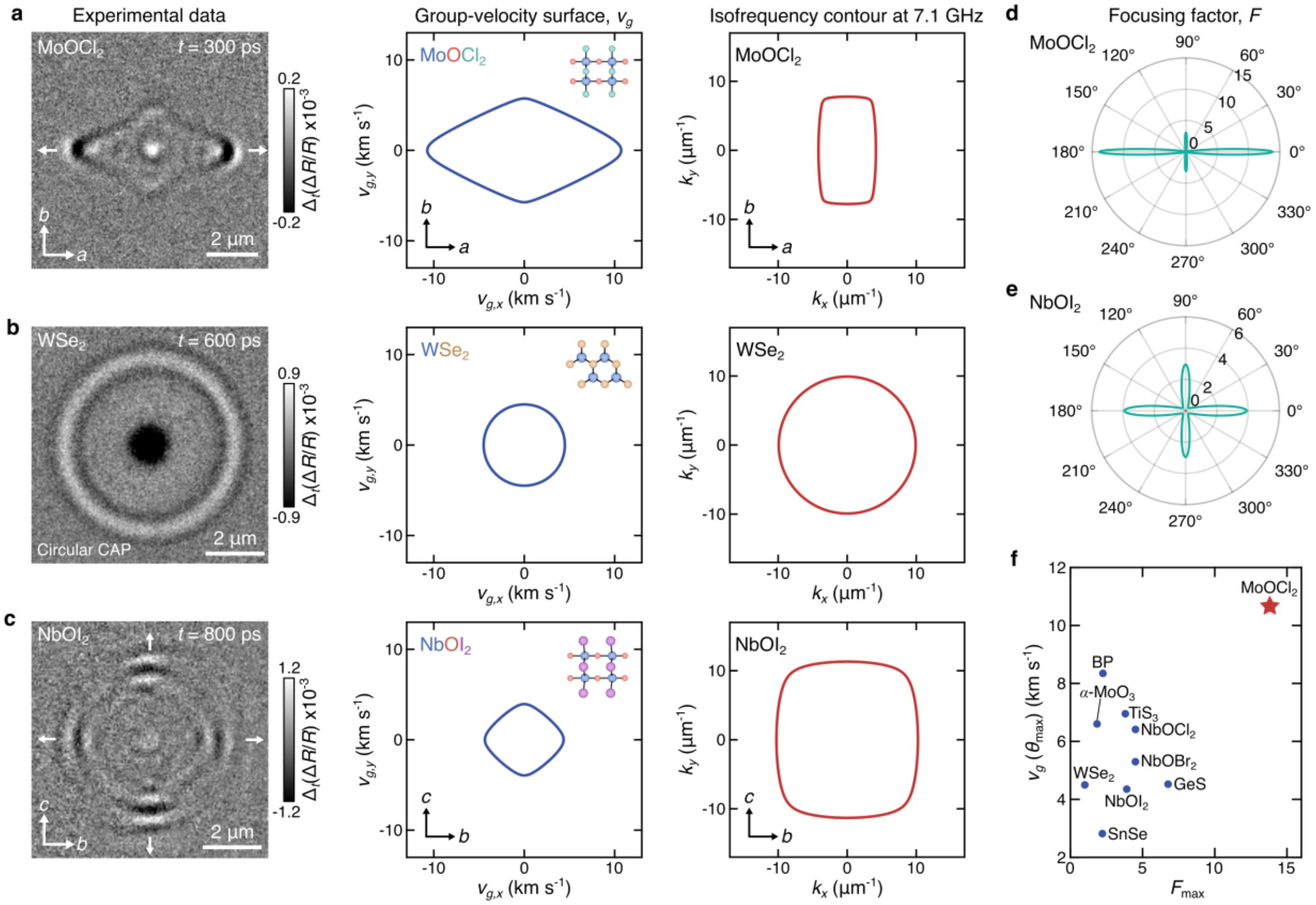

**Fig. 4. Benchmarking acoustic phonon anisotropy in vdW materials. a–c,** Acoustic phonon transport in (**a**) $MoOCl_2$, (**b**) $WSe_2$, and (**c**) $NbOI_2$. Left, stroboSCAT $\Delta_t(\Delta R/R)$ images acquired at the indicated pump-probe delays (see Methods for details). White arrows indicate the dominant propagation directions. $MoOCl_2$ exhibits strongly self-collimated CAP wavefronts along the *a* axis, $WSe_2$ shows a nearly circular CAP wavefront, and $NbOI_2$ shows biaxial acoustic focusing. Center and right, calculated quasi-longitudinal acoustic (qLA) group velocity surface, $v_g$, and isofrequency contour (IFC) at 7.1 GHz, respectively, using monolayer elastic parameters obtained from first-principles calculations[17,44,63] (Table 1). Insets show the crystal structures. **d–e,** Angular focusing factor, $F(\theta)$, of the qLA branch for monolayer (**d**) $MoOCl_2$ and (**e**) $NbOI_2$. Higher $F$ indicates stronger directional focusing associated with a flatter IFC. **f,** Comparison of vdW materials in terms of the maximum focusing factor, $F_{max} = F(\theta_{max})$, and the corresponding group velocity magnitude, $v_g(\theta_{max})$, where $\theta_{max}$ is the wavevector angle at which $F$ is maximized (Supplementary Note 8). The values are calculated using monolayer elastic parameters reported from first-principles studies (Supplementary Table 1). $MoOCl_2$ combines the strongest single-axis phonon focusing with a high group velocity.

The flattened qLA IFC of $MoOCl_2$ can be traced to a distinctive hierarchy of its in-plane elastic constants. Within the 2D orthorhombic Christoffel model, the elastic constants $C_{11}$ and $C_{22}$ determine the longitudinal stiffnesses along the *a* and *b* axes respectively; $C_{12}$ describes the coupling between orthogonal normal strains, and $C_{66}$ governs in-plane shear (Supplementary Note 8). $MoOCl_2$ exhibits the hierarchy $C_{11} > C_{22}$ together with $C_{11} \gg C_{12}$, $C_{66}$ (Table 1). The large $C_{11}/C_{22}$ ratio produces the strong velocity contrast between the in-plane axes and elongates the qLA IFC, which we attribute to the underlying difference in bonding along each direction: the more rigid Mo–O chains along $a$ and softer, Peierls-distorted Mo–Mo dimers along $b$. In an isotropic medium such as $WSe_2$, $C_{11} = C_{22}$ and $C_{66} = (C_{11} - C_{12})/2$, yielding a circular IFC (Fig. 4b). However, this elastic anisotropy alone is insufficient to generate extended flat segments. Appreciable cross-axis and shear coupling tend to mix the lattice displacements and round the IFC, which is exemplified by the example of black phosphorene (BP). Despite a large stiffness contrast between the highly anisotropic zigzag and armchair directions, the qLA IFC in BP remains lenticular rather than flattened (Extended Data Fig. 6). By contrast, the Mo–O bonds and Mo–Mo dimers directly align to the in-plane $a$ and $b$ axes, respectively, of $MoOCl_2$, such that strain along one axis is accommodated largely by bond stretching along that axis alone, keeping $C_{12}$ and $C_{66}$ small. Selectively reducing $C_{12}$ and $C_{66}$ in the model for BP progressively flattens the IFC (Extended Data Fig. 6), demonstrating that weak inter-axis and shear coupling are essential in addition to strong elastic anisotropy. These results identify the combined hierarchy of elastic constants $C_{11} > C_{22}$ and $C_{11} \gg C_{12}$, $C_{66}$ as the key condition for uniaxial phonon canalization in $MoOCl_2$.

To determine whether uniaxial canalization is universal to transition metal oxyhalides or sensitive to subtle differences in lattice distortion and metallicity, we model and image CAP propagation in $NbOI_2$ (Fig. 4c, Supplementary Video 4). $NbOI_2$ has one fewer $d$-electron than $MoOCl_2$, so although $NbOI_2$ has a similarly anisotropic bonding environment, it is a semiconductor. Its Nb–O chains are polar, with Nb displaced off-center by a second-order Jahn–Teller distortion[64]. $NbOI_2$ retains weak inter-axis and shear coupling due to the orthogonal bonding pattern, as reflected by $C_{12}$ and $C_{66}$ being small relative to $C_{11}$ and $C_{22}$ (Table 1)[44]. However, its $C_{11}$ is much lower than that of $MoOCl_2$, reflecting differences in the local Nb–O bonding environment, including the empty Nb $d_{xz}/d_{yz}$ states along the Nb–O chains and the alternating long and short Nb–O bonds introduced by the polar distortion. As a result, $C_{11}$ is similar to $C_{22}$, which remains soft owing to the Peierls dimerization along the Nb···Nb direction. The qLA IFC is therefore square-like with moderately flat segments along both in-plane axes, and stroboSCAT reveals focused CAP wavefronts along both crystallographic axes (Fig. 4c, Supplementary Fig. 12). The oxyhalide structural motif provides the weak inter-axis and shear coupling, while the degree of bond stiffness anisotropy is shaped by the $d$-electron count and lattice distortions, leading to far more pronounced uniaxial canalization in $MoOCl_2$.

Using monolayer elastic constants reported from first-principles studies (Table 1, Supplementary Table 1), we calculate the angular dependence of phonon focusing for $MoOCl_2$, $NbOI_2$, and a broader set of vdW materials (Supplementary Fig. 11) to benchmark $MoOCl_2$ for directional acoustic transport. To quantify the degree of phonon focusing, we define a geometric focusing factor, $F(\theta) = |\mathrm{d}\psi/\mathrm{d}\theta|^{-1}$, where $\psi$ is the propagation angle of $\mathbf{v}_\mathrm{g}$ and $\theta$ is the polar angle of $\mathbf{k}$[34,35] (Supplementary Note 8). For an isotropic medium, $\psi = \theta$ and $F = 1$ in all directions. A large $F(\theta)$ indicates strong directional focusing because a broad range of wavevectors is mapped onto group velocities with nearly the same direction. For $MoOCl_2$, the qLA branch exhibits a pronounced focusing maximum along $a$, with $F = 13.8$, compared with $F = 3.1$ along $b$ (Fig. 4d). $NbOI_2$ exhibits weaker and more symmetric focusing along its two in-plane axes, with $F = 3.9$ and $F = 3.0$, respectively (Fig. 4e). Figure 4f compares the maximum focusing factor, $F_{\mathrm{max}} = F(\theta_{\mathrm{max}})$, with the corresponding group velocity magnitude, $v_g(\theta_{\mathrm{max}})$. $MoOCl_2$ combines the largest $F_{\mathrm{max}}$ with the highest $v_g(\theta_{\mathrm{max}})$, placing it in a clearly distinct regime of strong directional focusing and high acoustic velocity.

## Highly anisotropic in-plane thermal transport at room temperature

Carrying such strong directionality into diffusive thermal transport would be highly valuable for thermal management, for example enabling rapid heat removal toward a designated sink while limiting thermal cross-talk to neighboring regions[9,65,66]. Whether the canalization of acoustic phonons in $MoOCl_2$ extends to room-temperature directional heat transport, however, is not obvious. Thermal transport involves a broad population of phonon branches and frequencies, and short mean free paths can wash out the directionality of individual propagating modes[7,10,67]. In a metal, electrons can further influence thermal transport through both electron–phonon scattering and direct electronic heat conduction. This issue is particularly intriguing in $MoOCl_2$, a bad metal in which the conventional Wiedemann–Franz relation may not reliably describe the electronic thermal contribution[68,69]. Here, we directly image in-plane heat flow in $MoOCl_2$ by tracking the lateral spreading of the thermally generated change in reflectivity following the localized pump-induced temperature jump[22,23,70]. In contrast to $\Delta_t(\Delta R/R)$ images to isolate propagating CAPs, here we analyze $\Delta R/R$ directly on nanosecond timescales, where the slowly varying thermal response dominates.

As shown in Fig. 5a, the initially isotropic Gaussian profile of the pump-induced temperature jump evolves into an elliptical one, revealing substantially faster heat spreading along the $a$ axis. To extract the thermal diffusivities, $D$, we analyzed the time-dependent mean-square displacement of the thermal profile, $\mathrm{MSD} = \sigma^2(t) - \sigma^2(t = 0) = 2Dt$, where $\sigma$ denotes the Gaussian width of the thermal signal at time $t$ (Fig. 5b)[22,23]. Along $a$, the MSD increases linearly over the measured 10 ns window, characteristic of diffusive transport. Along $b$, the MSD exhibits an apparent superdiffusive behavior at early delays before entering a linear diffusive regime. Measurements at multiple positions on the $MoOCl_2$/hBN sample yield mean thermal diffusivities of $D_a = 29.6 \pm 0.3$ $mm^2$ $s^{-1}$ and $D_b = 9.5 \pm 0.3$ $mm^2$ $s^{-1}$, corresponding to an anisotropy ratio of $D_a/D_b = 3.1$ (Supplementary Table 3). Because the hBN spacer provides an additional lateral heat spreading pathway and modifies heat leakage into the substrate, the diffusivities extracted from the $MoOCl_2$/hBN heterostructure differ from the intrinsic response of $MoOCl_2$. The convolution of thermal transport in $MoOCl_2$ and hBN following interlayer heat flow may also contribute to the apparent early-time superdiffusive behavior along $b$. We therefore repeated the measurements on $MoOCl_2$ crystals placed directly on a coverslip. These samples exhibit clearly diffusive transport with lower diffusivities along both axes (Fig. 5c). The extracted mean thermal diffusivities are $D_a = 21.0 \pm 1.7$ $mm^2$ $s^{-1}$ and $D_b = 5.6 \pm 0.7$ $mm^2$ $s^{-1}$, reaching an anisotropy ratio of $D_a/D_b = 3.8 \pm 0.6$ (Supplementary Table 4).

We benchmark the anisotropic thermal transport of $MoOCl_2$ against other vdW materials by converting the experimentally measured thermal diffusivities to thermal conductivities, $\kappa$, using the density and specific heat obtained from first-principles calculations (Supplementary Note 12). Because the same density and specific heat apply to both in-plane directions, the conductivity anisotropy is identical to the experimentally measured diffusivity anisotropy. For the sample without an hBN spacer, we obtain $\kappa_a = 39.9 \pm 3.2$ W $m^{-1}$ $K^{-1}$ and $\kappa_b = 10.6 \pm 1.2$ W $m^{-1}$ $K^{-1}$. Figure 5d compares the larger in-plane thermal conductivity, $\kappa_{\mathrm{fast}}$, with the anisotropy ratio, $\kappa_{\mathrm{fast}} / \kappa_{\mathrm{slow}}$ (Supplementary Table 5). Although large thermal anisotropies are common between in-plane and cross-plane directions of layered vdW materials[65,71–73], anisotropy with the vdW plane is generally much more modest, with experimentally established ratios often of order 1–2. Among vdW materials, $MoOCl_2$ has the largest in-plane anisotropy ratio while retaining a fast-axis thermal conductivity of ~40 W $m^{-1}$ $K^{-1}$.

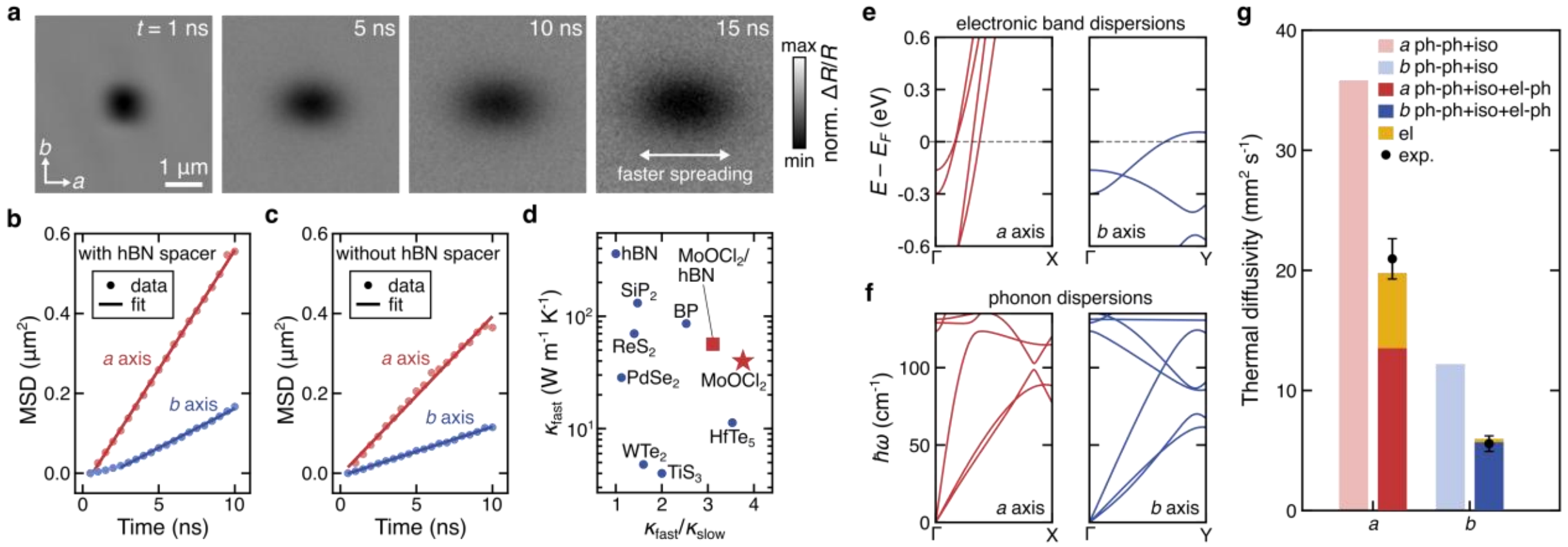

**Fig. 5. Highly anisotropic in-plane thermal transport in $MoOCl_2$ at room temperature. a,** Time-resolved stroboSCAT images of heat-induced transient reflectivity contrast, $\Delta R/R$, in a $MoOCl_2$ crystal with a bottom hBN spacer. The optically generated hot spot expands into an elliptical profile, revealing faster thermal diffusion along the *a* axis compared to the *b* axis. **b–c,** Temporal evolution of the mean-square displacement (MSD) of the thermal contrast along the *a* and *b* axes for $MoOCl_2$ with (**b**) and without (**c**) an hBN spacer. Solid lines are linear fits to the MSD evolution up to 10 ns. For the *b*-axis data in panel (**b**), the fit begins at 2.5 ns. The linear dependence of MSD on time indicates diffusive heat transport. **d,** Comparison of in-plane thermal conductivity anisotropy among representative vdW materials. The plot shows the larger in-plane thermal conductivity, $\kappa_{fast}$, versus the anisotropy ratio, $\kappa_{fast}/\kappa_{slow}$ (Supplementary Table 5). **e–f,** Calculated electronic band dispersions near the Fermi level (**e**) and low-frequency phonon dispersions (**f**) from the first Brillouin-zone center to the boundary for wavevectors parallel to the crystallographic *a* and *b* axes (labels X and Y, respectively). The dashed lines in **e** indicate the Fermi level, $E_F$. **g,** Calculated and measured thermal diffusivities along the *a* and *b* axes at 300 K. Light red and blue bars show the phonon contributions calculated with phonon–phonon scattering and natural-isotope scattering (ph-ph+iso), whereas dark red and blue bars additionally include electron–phonon scattering (ph-ph+iso+el-ph). Yellow segments indicate the electronic contributions (el), which are stacked on the dark bars to give the total calculated thermal diffusivities. Black symbols show the experimental thermal diffusivities measured without an hBN spacer, with error bars indicating experimental uncertainties.

To connect the thermal anisotropy in Fig. 5a–d to the microscopic physics underlying CAP propagation (Figs. 2–4), and to identify the carriers of heat responsible for the observed in-plane anisotropy, we calculated the electronic and phonon contributions to thermal transport in $MoOCl_2$ (Fig. 5e–g, Supplementary Note 14). Bands near the Fermi level disperse strongly along *a* (Γ–X) but are substantially flatter along *b* (Γ–Y), consistent with the quasi-one-dimensional metallic response of $MoOCl_2$ (Fig. 5e). The low-frequency phonon branches are likewise more dispersive along *a* than along *b* (Fig. 5f), providing microscopic context for the directional thermal transport across the phonon spectrum.

The calculated total thermal diffusivities at 300 K are 19.8 and 6.0 $mm^2$ $s^{-1}$ along *a* and *b*, respectively, falling within experimental uncertainty for samples without an hBN spacer (Fig. 5g). Their ratio, 3.3, agrees well with the measured anisotropy of 3.8. Our calculations indicate that phonons remain the principal heat carriers, accounting for approximately 68% and 95% of the total thermal conductivities along *a* and *b*, respectively, such that the bonding hierarchy responsible for acoustic canalization is also the key contributor to thermal anisotropy. The calculated electronic thermal conductivities, 12.0 and 0.6 W $m^{-1}$ $K^{-1}$ along *a* and *b*, are broadly consistent with the respective Wiedemann–Franz estimates, also showing an anisotropic electronic contribution that further enhances heat transport along *a*, albeit modestly. Conduction electrons also play a deleterious role by reducing phonon heat transport through electron–phonon scattering. Calculations show that scattering of phonons by electrons lowers the phonon contribution to the diffusivity by more than half along both axes relative to calculations with only phonon–phonon and natural-isotope scattering (Fig. 5g). Together, these results emphasize that the anisotropic lattice dynamics underlying canalized CAPs also support strongly directional thermal transport at room temperature.

# Outlook

Our results establish $MoOCl_2$ as an intrinsic quasi-1D router for both sound and heat, with directionality encoded in the crystal lattice rather than imposed through lithographic patterning. We directly visualize broadband, self-collimated CAPs that canalize along a single axis at a group velocity of 10.1 km $s^{-1}$. Due to suppressed transverse spreading, the canalization allows the CAPs to remain localized within the flake through multiple edge reflections, enabling an unpatterned crystal to function simultaneously as an acoustic waveguide and a lateral gigahertz cavity at room temperature. This behavior originates from a distinctive elastic hierarchy in $MoOCl_2$ that combines a large stiffness contrast between in-plane axes with weak inter-axis and shear coupling. This directionality also manifests in diffusive thermal transport, producing an in-plane thermal anisotropy of up to 3.8, to our knowledge the largest reported among vdW materials. Because this anisotropy originates from the underlying bonding and lattice distortion, external perturbations such as strain may provide an in-situ route to tune the degree and direction of phonon canalization. $MoOCl_2$ is compatible with vdW integration, and its ambient stability makes it well suited to directional thermal management, compact acoustic circuitry, and phonon-mediated quantum transduction in integrated devices.

# Methods

## Crystal synthesis

Single crystals of $MoOCl_2$ and $NbOI_2$ were synthesized using the chemical vapor transport method[64,74]. For $MoOCl_2$, $MoO_3$ (99.998%, Thermo Scientific) and $MoCl_3$ (99.98%, BTC) were combined in a 1:2 stoichiometric ratio under a nitrogen atmosphere and sealed in a 12 cm fused silica tube (OD = 12.7 mm, ID = 10.5 mm). The reagents were heated at the 400°C side and the product formed at the 300 °C side of a two-zone furnace. For $NbOI_2$, Nb (99.99%, Thermo Scientific Puratronic), $Nb_2O_5$ (99.9985%, Thermo Scientific Puratronic), and $I_2$ (99.99+%, Sigma Aldrich) were combined in a 3:2:5 stoichiometric ratio and sealed in a 12 cm fused silica tube (OD = 12.7 mm, ID = 10.5 mm). The reagents were heated at the 550 °C side and the product formed at the 500 °C side of a two-zone furnace. Excess $I_2$ was sublimated by heating the product side at 100 °C prior to opening the tube. Reagents were used as received. Single crystals of $WSe_2$ were purchased from HQ Graphene.

## Sample preparation

$MoOCl_2$/hBN/coverslip heterostructure assembly was performed using a polycarbonate (PC)-assisted dry-transfer technique. First, $MoOCl_2$ flakes were exfoliated onto hexamethyldisilazane (HMDS)-treated $SiO_2$/Si wafers; this HMDS surface treatment reduces substrate adhesion to facilitate efficient flake pick-up. A PC film supported by a polydimethylsiloxane (PDMS) dome was aligned and brought into contact with the target $MoOCl_2$ flake at 150 °C. The system was then allowed to cool to 90 °C before retracting the stamp to successfully detach and pick up the flake. Next, an exfoliated boron nitride (BN) flake was sequentially picked up directly underneath the suspended $MoOCl_2$. The fully assembled stack was transferred and melted onto a 100 µm-thick glass coverslip at 190 °C. Finally, the PC polymer residue was dissolved and removed by washing the substrate through successive iterations of chloroform and isopropyl alcohol (IPA).

For samples prepared without heterostructure assembly, bulk crystals were mechanically exfoliated using Scotch tape. $MoOCl_2$ flakes were further exfoliated using thermal release tape before being transferred onto glass coverslips. $NbOI_2$ flakes were instead transferred onto bare sapphire substrates. Before transfer, the substrates were cleaned by sequential ultrasonication in acetone, isopropanol, and deionized water.

## StroboSCAT for imaging phonon propagation and thermal transport

The dynamics of the ballistic coherent phonons in $MoOCl_2$ were measured using two stroboSCAT setups for different temporal resolutions and windows. A femtosecond stroboSCAT setup was used for measurements requiring higher temporal resolution over shorter pump-probe delay ranges, such as the data shown in Fig. 2. A picosecond stroboSCAT setup was used for measurements requiring longer delay ranges, including the lateral acoustic cavity measurements in Fig. 3 and the thermal diffusion measurements in Fig. 5. The femtosecond setup was also used to measure both $WSe_2$ and $NbOI_2$. All measurements were performed at room temperature.

For the femtosecond setup, the light source consisted of a 40 W Yb:KGW ultrafast regenerative amplifier (Light Conversion Carbide, 40 W, 1030 nm fundamental, 1 MHz repetition rate) coupled to an optical parametric amplifier (OPA, Light Conversion, Orpheus-F). The OPA signal pulses at 720 nm were spectrally filtered by a bandpass filter (Thorlabs, FBH720-10) and used as the pump. Broadband white light was generated by focusing the 1030 nm fundamental output of the Carbide laser onto a YAG window (EKSMA Optics, 555-7124). The white light probe was spectrally filtered at 610 nm using a bandpass filter (Thorlabs, FBH610-10). The pump pulse train was modulated using an optical chopper, and the pump-probe delay was controlled using a mechanical delay line. The probe was predominantly polarized along the crystallographic *a* axis of $MoOCl_2$ during the measurements. For the $WSe_2$ measurements, the pump wavelength was 515 nm. For the $NbOI_2$ measurements, the pump and probe wavelengths were 515 nm and 560 nm, respectively.

For the picosecond setup, 610 nm probe pulses were generated from an NKT Photonics SuperK Extreme (Fianium) white light supercontinuum laser coupled to an acousto-optic tunable filter (AOTF) with a pulse duration of ~30 ps. Pump pulses at 725 nm were generated using a PicoQuant laser diode (LDH-D-C-730) driven by a PicoQuant laser driver (PDL-828-S “SEPIA II” equipped with a SOM 828-D oscillator). The laser diode driver was triggered by the synchronization signal from the supercontinuum laser at a repetition rate of 7.814 MHz. Pump-probe delays were controlled electronically using the delay capabilities of the diode driver. In this setup, a polarizer and half-wave plate were placed in the probe excitation path, and a linear polarizer was placed in the detection path to control the probe polarization. Unless otherwise stated, the probe polarization was aligned along the *a* axis of $MoOCl_2$.

The pump-probe microscope and detection geometry were similar for both setups. Pump pulses were focused onto the sample using a high numerical-aperture oil-immersion objective (Leica HC Plan Apo 63x, 1.4 NA oil immersion). Probe pulses were focused onto the back focal plane of the same objective to provide widefield illumination of the sample. The reflected and scattered probe light was collected by the objective and imaged onto a complementary metal-oxide-semiconductor camera (FLIR BFSU3-28S5M-C with a Sony IMX 421 global shutter sensor). A shortpass filter (Thorlabs, FESH0650) was set up at the imaging path to reject residual pump light. For transient reflectance spectroscopy measurements (Supplementary Fig. 3), the collected probe from the picosecond setup was directed through a slit aperture and spectrally dispersed using a prism before detection.

### Density functional theory and phonon/electron transport calculations

Density-functional calculations used ABACUS[75], PBEsol[76], and D3(BJ) dispersion corrections[77,78]. Harmonic and third-order force constants were obtained with phono3py[79] in a $3 \times 3 \times 2$ supercell using a MACE potential[80,81] fine-tuned on PBEsol data. Electronic bands and finite-difference electron–phonon matrix elements were interpolated in a 28-function Wannier representation[82,83]. Phoebe[84] calculations used the relaxation-time approximation with phonon and electronic Wigner corrections[85,86], including three-phonon, natural-isotope, and phonon–electron scattering for lattice transport and electron–phonon scattering for electronic transport. The $q$- and $k$-point meshes were $20 \times 20 \times 14$ and $40 \times 40 \times 28$, respectively. Calculated thermal diffusivities were obtained from $D_i = (\kappa_{ph,i} + \kappa_{el,i})/(C_{V,ph} + C_{V,el})$, where $C_{V,ph}$ and $C_{V,el}$ are the calculated phonon and electronic volumetric heat capacities. Essential computational parameters and details are given in the Supplementary Note 14.

### Finite-element simulations

2D Finite-element simulations of in-plane elastic-wave propagation were performed in COMSOL Multiphysics using the Elastic Waves, Time Explicit interface. $MoOCl_2$ and $WSe_2$ were modeled as 2D elastic media using their respective elastic tensors (Table 1). The simulated region extended from $x$ = -8 to 8 μm, with the crystallographic *a* axes of $MoOCl_2$ aligned along the $x$ direction. A localized, radially symmetric body-force density was applied at $x = y = 0$ to launch elastic waves. The temporal excitation was described by a Ricker-type pulse with a center frequency of 14 GHz. Absorbing layers and low-reflecting boundaries were used along the transverse boundaries to suppress reflections. To quantify the amplitudes of successive returning waves, the longitudinal normal strain along the $x$ axis was recorded with a point probe at the center of the cavity.

## Data availability

The data generated in this study are displayed in the manuscript and supplementary information. Raw data files are available from the corresponding authors upon request.

## Code availability

The details of the simulations are described in Methods. Additional information related to this paper is available from the corresponding authors upon request.

## Acknowledgements

The authors thank Chenxin Zhang for assistance with the calculations, Andrey Baydin for helpful discussions and Sithmi Hewage for assistance with the measurements. The authors thank Ryo Mizuta Graphics for providing the Blender model of the microscope objective shown in Fig. 1.

## Funding

This research was primarily supported by the National Science Foundation through the Columbia University Materials Research Science and Engineering Center (MRSEC) under NSF Award No. DMR-2614607. Van der Waals structure fabrication was supported by Programmable Quantum Materials, an Energy Frontier Research Center funded by the US Department of Energy (DOE), Office of Science, Basic Energy Sciences, under award DE-SC0019443. Pump-probe measurements were supported by the National Science Foundation (NSF) through a CAREER Award under grant number DMR-2441776, and by the Beckman Young Investigator award from the Arnold and Mabel Beckman Foundation (M.D.). The initial development of stroboSCAT instrumentation was supported by grant number DMR-2115625. Cavity research was supported by the Julian Schwinger Foundation (DNB). Synthesis work at Columbia University is funded in part by the Gordon and Betty Moore Foundation EPiQS Initiative, Grant GBMF14623 (X.R.). The Flatiron Institute is a division of the Simons Foundation.

## Author contributions

F.T., D.N.B., and M.D. conceptualized and designed this study. S.L.M. exfoliated and prepared the $MoOCl_2$ heterostructure. F.T. performed the stroboSCAT measurements on $MoOCl_2$ with assistance from A.K.L., A.S.D., Y.H., D.X., N.B., S.B., and A.A. E.D.L., A.S., and M.S. performed the theoretical analysis and first-principles simulations of electronic and phononic properties, as well as of the macroscopic specific heat and thermal diffusivity. A.K.L. and S.W.C. exfoliated and prepared the $NbOI_2$ and $WSe_2$ samples, respectively, and performed the corresponding optical measurements. F.T. analyzed the data and performed the elastic model calculations. E.L. and J.C. synthesized the $MoOCl_2$ crystals. D.G.C. synthesized the $NbOI_2$ crystals. C.N. and X.R. supervised the crystal growth. A.S.D. performed the atomic force microscopy measurements on the $MoOCl_2$ heterostructure. W.M.K., S.X., Y.S., F.L.R., and A.J.M. helped to interpret the data. F.T., D.N.B., and M.D. wrote the manuscript, with input from all authors.

## Competing interests

The authors declare no competing interests.

# Extended data figures

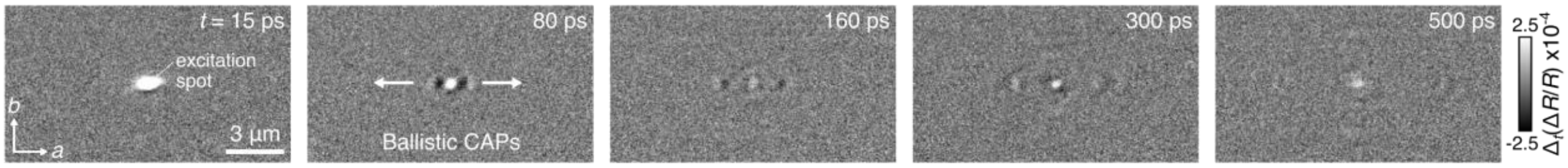

**Extended Data Fig. 1. Shorter CAP propagation length without an hBN spacer.** StroboSCAT $\Delta_t(\Delta R/R)$ images of a $MoOCl_2$ crystal placed directly on a cover slip without an hBN spacer. Self-collimated ballistic CAPs are visible at early delays but decay rapidly during propagation. The shorter propagation length is likely due to stronger surface coupling and acoustic leakage into the coverslip, which are suppressed when an hBN spacer is inserted between $MoOCl_2$ and the substrate[59].

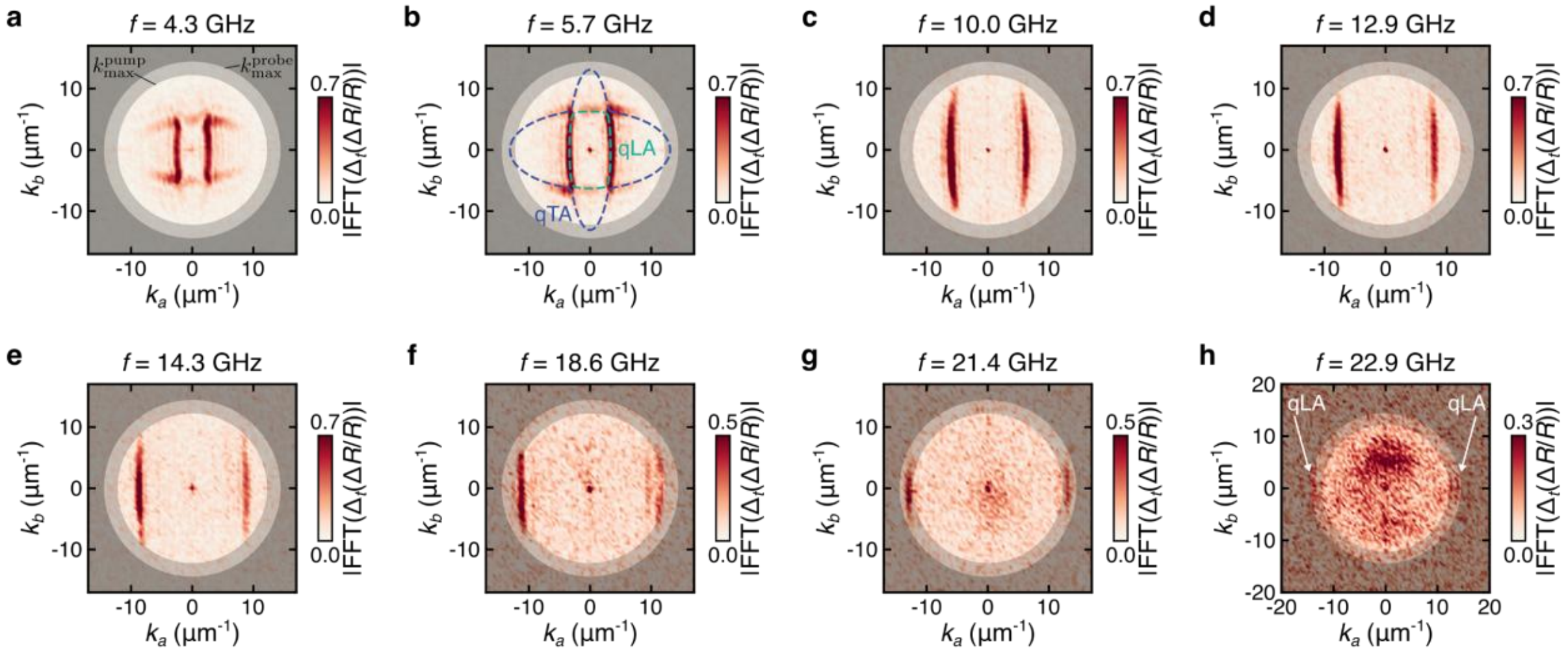

**Extended Data Fig. 2. Measured isofrequency contours at various frequencies. a–h,** Two-dimensional ($k_a$, $k_b$) slices of the three-dimensional Fourier magnitude, $|FFT(\Delta_t(\Delta R/R))|$, extracted at selected frequencies. The inner and outer circular boundaries of the gray-shaded regions indicate the characteristic maximum in-plane momenta, $k_{max} = 2\pi NA/\lambda$, associated with the 720 nm pump and 610 nm probe, respectively. The intermediate shaded region lies beyond the pump $k_{max}$ but within the probe $k_{max}$, whereas the outer shaded region lies beyond both limits. At low frequencies, the spectra resolve both rectangular qLA features together with cusp-like qTA features near the diagonal directions (Fig. 2, Extended Data Fig. 5). The cyan and blue dashed lines in (**b**) show the IFCs of the qLA and qTA modes, respectively, calculated using the 2D elastic model (Supplementary Note 8, Fig. 4a, Extended Data Fig. 5). As the frequency increases, the IFCs expand toward larger momenta and are progressively truncated by the finite optical momentum range. The extended, nearly flat qLA segments persist over a broad frequency range, consistent with broadband self-collimated CAP propagation. The left–right intensity asymmetry of the qLA branches arises from additional damping of one propagating CAP component due to local surface inhomogeneity.

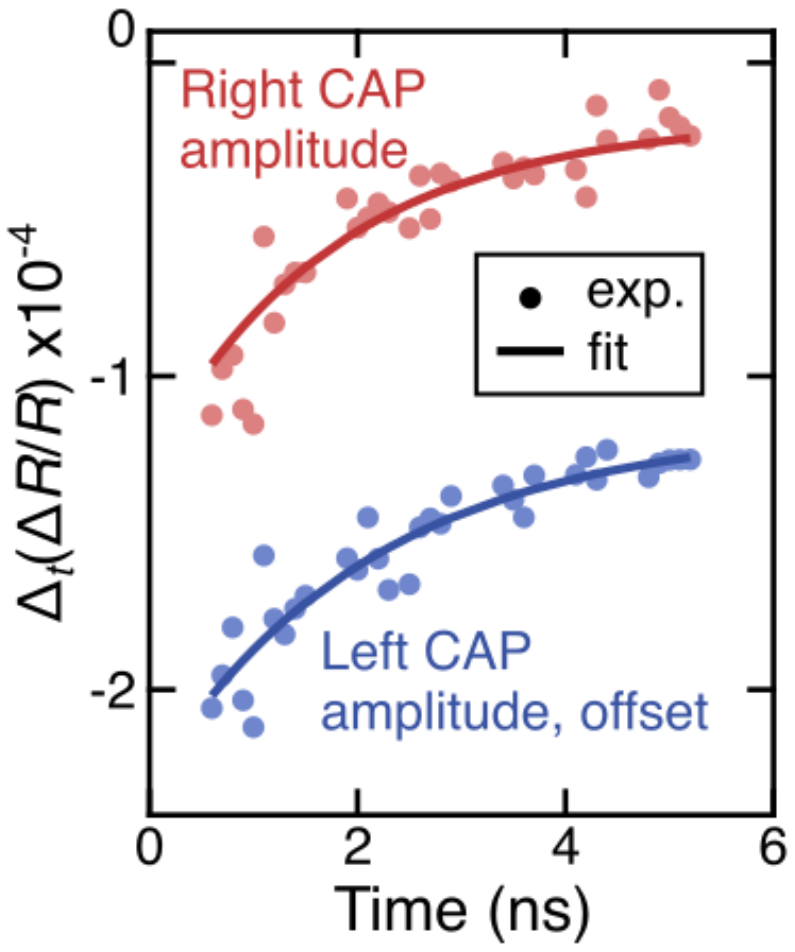

**Extended Data Fig. 3. Decay dynamics of CAP amplitudes.** Time evolution of the CAP amplitudes extracted from Fig. 3b for the initially right- and left-propagating CAPs. Solid lines are exponential fits. The left-propagating CAP data are vertically offset for clarity.

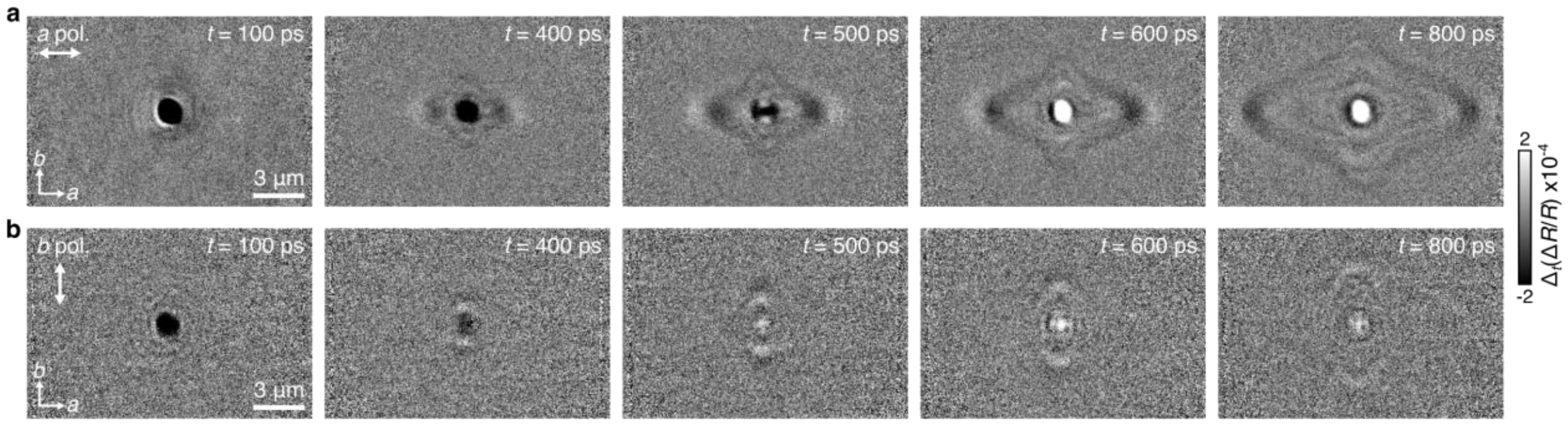

**Extended Data Fig. 4. Polarization-selective detection of qLA CAPs.** StroboSCAT $\Delta_t(\Delta R/R)$ images acquired with the probe linearly polarized along (**a**) the *a* axis and (**b**) the *b* axis at selected pump-probe delays. The self-collimated *a*-axis CAPs are prominent for *a*-polarized probe but are strongly suppressed for *b*-polarized probe. This polarization dependence indicates that the *a*-axis propagating CAPs are qLA and primarily modulate the *a* axis reflectance through longitudinal strain along the *a* axis. The qTA features propagating mainly along the *b* axis become slightly stronger for *b*-polarized probe.

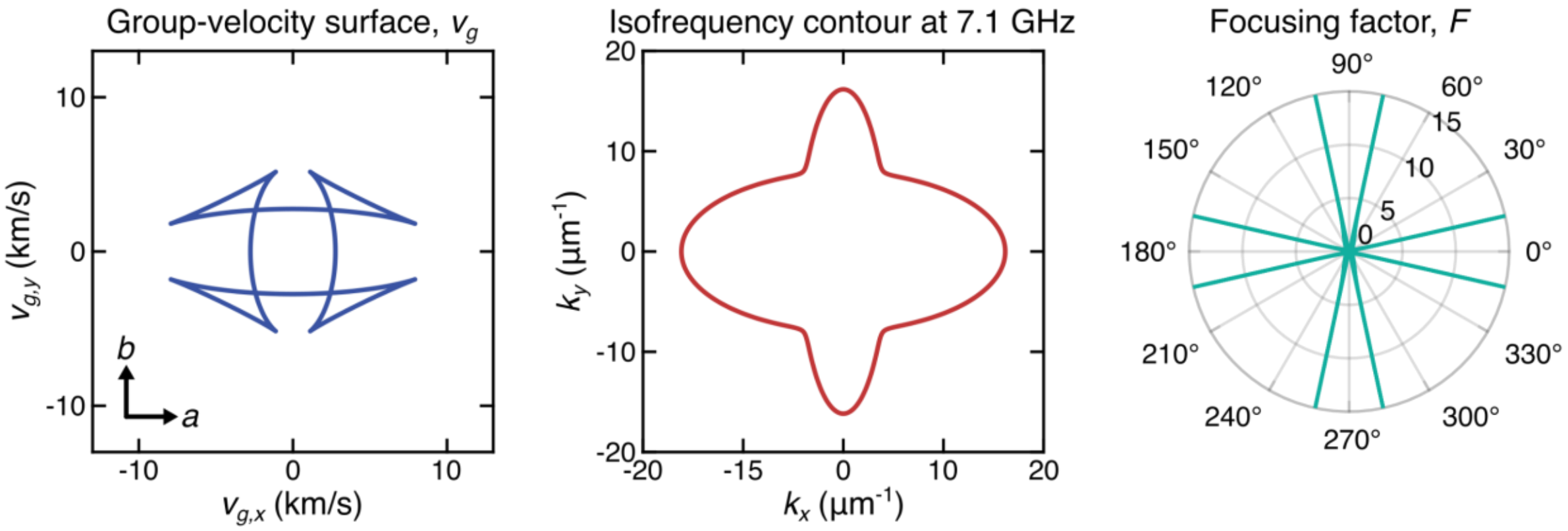

**Extended Data Fig. 5. qTA phonon properties in monolayer $MoOCl_2$.** Calculated qTA group velocity surfaces, $v_g$, IFCs at 7.1 GHz, and focusing factor, $F(\theta)$, for monolayer $MoOCl_2$. Unlike the qLA mode, the qTA mode shows a cross-shaped, four-lobed IFC with cusp-like features at the diagonal directions. These local singularities produce caustic focusing along selected directions and lead to divergent peaks in $F(\theta)$.

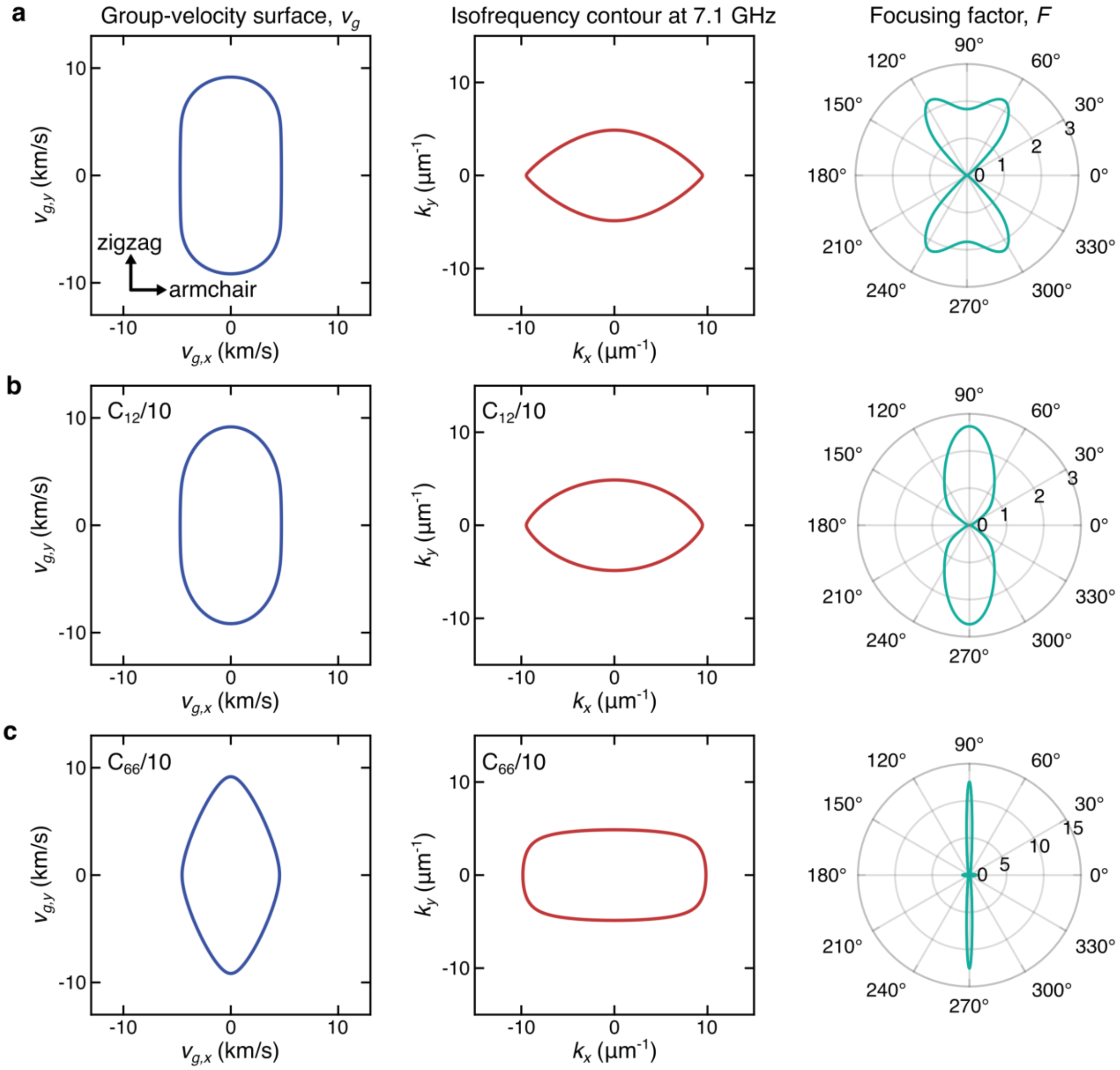

**Extended Data Fig. 6. Shear coupling limits qLA self-collimation in black phosphorene (BP).** Calculated qLA group velocity surfaces, $v_g$, IFCs at 7.1 GHz, and focusing factor, $F(\theta)$, for (**a**) BP, (**b**) BP with off-axis elastic constant $C_{12}$ reduced by a factor of 10, and (**c**) BP with shear elastic coupling constant $C_{66}$ reduced by a factor of 10. Despite strong elastic anisotropy between the zigzag and armchair directions, BP exhibits a lenticular qLA IFC without extended flat segments. Reducing $C_{12}$ enhances focusing slightly, whereas suppressing $C_{66}$ produces a flattened IFC and strong focusing along the zigzag direction. These results show that shear elastic coupling rounds the qLA IFC in BP, and that a sufficiently weak $C_{66}$ is important for realizing self-collimation.